\documentclass[twocolumn]{aastex63}
\usepackage{graphicx,times}

\usepackage{amssymb,amsmath}
\usepackage{amsfonts}
\usepackage{subfigure}
\usepackage{natbib}
\shorttitle{SpecCLIP stellar ages}
\shortauthors{Feng et al.}
\usepackage{multirow}
\usepackage{lineno}

\DeclareUnicodeCharacter{02BC}{'}
\DeclareUnicodeCharacter{2212}{-}
\usepackage{hyperref}
\hypersetup{
    colorlinks=true,      
    linkcolor=blue,       
    urlcolor=blue,        
    citecolor=blue        
    }

\begin{document}
\title{The SpecCLIP Gaia DR4 Catalog III: Stellar Ages from Isochrone Fitting}

\author[0009-0002-6876-4851]{Qikang Feng}
\affiliation{Department of Astronomy, School of Physics, Peking University, Beijing 100871, China\\}
\affiliation{Kavli Institute for Astronomy and Astrophysics, Peking University, Beijing 100871, China\\}

\author[0000-0003-3250-2876]{Yang Huang}
\affiliation{School of Astronomy and Space Science, University of Chinese Academy of Sciences, Beijing, 101408, China\\}
\affiliation{National Astronomical Observatories, Chinese Academy of Sciences, Beijing 100101, China\\}

\author[0009-0006-7193-4443]{Hao Wu}
\affiliation{Department of Astronomy, School of Physics, Peking University, Beijing 100871, China\\}
\affiliation{Kavli Institute for Astronomy and Astrophysics, Peking University, Beijing 100871, China\\}

\author[0009-0008-7479-0742]{Bowen Zhang}
\affiliation{National Astronomical Observatories, Chinese Academy of Sciences, Beijing 100101, China\\}
\affiliation{School of Astronomy and Space Science, University of Chinese Academy of Sciences, Beijing, 101408, China\\}

\author[0009-0007-5610-6495]{Hongrui Gu}
\affiliation{School of Astronomy and Space Science, University of Chinese Academy of Sciences, Beijing, 101408, China\\}
\affiliation{National Astronomical Observatories, Chinese Academy of Sciences, Beijing 100101, China\\}

\author[0009-0006-7556-8401]{Chuanjie Zheng}
\affiliation{School of Astronomy and Space Science, University of Chinese Academy of Sciences, Beijing, 101408, China\\}

\author[0000-0002-8328-1447]{Xiaosheng Zhao}
\affiliation{Department of Physics \& Astronomy, The Johns Hopkins University, Baltimore, MD 21218, USA}

\author[0000-0002-9796-1507]{Shenglan Sun}
\affiliation{Department of Astronomy, School of Physics, Peking University, Beijing 100871, China\\}
\affiliation{Kavli Institute for Astronomy and Astrophysics, Peking University, Beijing 100871, China\\}

\author[0000-0002-3239-4222]{Payel Das}
\affiliation{School of Mathematics and Physics, University of Surrey, Guildford, GU2 7XH, UK\\}

\author[0009-0008-5286-1060]{Shunhong Deng}
\affiliation{School of Astronomy and Space Science, University of Chinese Academy of Sciences, Beijing, 101408, China\\}

% TODO: Add ORCID for Sihan Lu
\author{Sihan Lu}
\affiliation{Department of Astronomy, School of Physics, Peking University, Beijing 100871, China\\}
\affiliation{Kavli Institute for Astronomy and Astrophysics, Peking University, Beijing 100871, China\\}

\author{Meng Guo}
\affiliation{Shandong Computer Science Center (National Supercomputing Center in Jinan), Qilu University of Technology (Shandong Academy of Sciences), Jinan, Shandong, 250013, China}
\affiliation{Jinan Institute of Supercomputing Technology, Jinan, Shandong, 250103, China}

% TODO: Add ORCID for Yan Luo
\author[0009-0007-8411-6287]{Yan Luo}
\affiliation{Department of Astronomy, School of Physics, Peking University, Beijing 100871, China\\}
\affiliation{Kavli Institute for Astronomy and Astrophysics, Peking University, Beijing 100871, China\\}

\author[0000-0003-4573-6233]{Timothy C. Beers}
\affiliation{Department of Physics and Astronomy, University of Notre Dame, Notre Dame, IN 46556, USA }
\affiliation{Joint Institute for Nuclear Astrophysics—Center for the Evolution of the Elements (JINA-CEE), USA}

\author[0000-0002-7727-1699]{Huawei Zhang}
\affiliation{Department of Astronomy, School of Physics, Peking University, Beijing 100871, China\\}
\affiliation{Kavli Institute for Astronomy and Astrophysics, Peking University, Beijing 100871, China\\}

\correspondingauthor{Yang Huang, Huawei Zhang}
\email{huangyang@ucas.ac.cn, zhanghw@pku.edu.cn}

\begin{abstract}
Large and reliable stellar age catalogs are essential for tracing the evolution of the Milky Way. The availability of \emph{Gaia} XP spectra provides a unique opportunity to extend stellar age measurements to unprecedented sample sizes. We present one of the largest stellar age catalogs to date, comprising approximately 360 million stars from the \emph{Gaia} DR4 XP SpecCLIP catalog. Combining the metallicity, reddening, and distance estimates from SpecCLIP with \emph{Gaia} photometry, we derive intrinsic colors and absolute magnitudes and estimate stellar ages through Bayesian isochrone fitting. We further define a recommended sample of approximately 10 million main-sequence turn-off and subgiant stars, for which isochrone fitting yields the most reliable age estimates. The typical relative age uncertainty for this sample is approximately 17\%. We validate these ages using stellar age samples from previous studies, open clusters, and wide binaries, finding good agreement with reference ages and good consistency between binary components. An initial examination of the age--metallicity distribution of our recommended sample reveals a bimodal structure in the thin disk that may be linked to radial migration, as well as a localized overdensity that may be the signature of a starburst triggered by a disk passage of the Sagittarius dwarf spheroidal galaxy. In addition to stellar ages, the same isochrone-fitting framework provides estimates of initial stellar masses and  radii, as well as  surface gravities. These complementary stellar parameters broaden the applicability of the catalog to studies of stellar populations and stellar evolution.
\end{abstract}
%% Keywords should appear after the \end{abstract} command. \input{../../Documents/RGB}


\section{Introduction}
Understanding how the Milky Way formed and evolved is a fundamental question in astrophysics. Accurate stellar ages are crucial for this purpose, as they provide a direct means to trace the evolutionary histories of the Galaxy's components \citep[e.g.,][]{Twarog80, Soderblom10, YU18, Ruiz-Lara20, Xiang22, Ciuca24, Das24}. However, obtaining reliable stellar age estimates for large stellar samples remains a significant challenge.

The age of a star can be estimated using several methods, including nucleocosmochronometry \citep[e.g.,][]{Cowan91, Lugwig10}, isochrone fitting \citep[e.g.,][]{Sanders18, Xiang17}, asteroseismic analysis \citep[e.g.,][]{Sharma19, Wu23}, chemical abundance clocks \citep[e.g.,][]{Huang20, Chen24}, and stellar gyrochronology \citep[e.g.,][]{Barnes07, Lu21}. Among these approaches, isochrone fitting is particularly well suited to constructing large stellar age samples, as evidenced by its widespread use in some of the largest stellar age catalogs published to date \citep[e.g.,][]{Sanders18, Nataf24, Xiang25}. The primary reason is that isochrone fitting requires only basic stellar parameters, namely metallicity together with either intrinsic color or effective temperature ($T_{\rm eff}$), and either absolute magnitude or surface gravity ($\log g$). These quantities generally require considerably less observational effort to obtain than the observables needed by other age-dating methods, such as the high-quality time-domain data required for asteroseismic analysis and stellar gyrochronology, or the precise abundances of specific elements (e.g., U, Th, C, N, and Y) required for nucleocosmochronometry and chemical abundance clocks. Consequently, with current observational capabilities, the input parameters for isochrone fitting can be obtained much more efficiently and for far larger stellar samples than those required by other age-dating methods.

Beyond stellar ages, isochrone fitting enables the simultaneous determination of several fundamental stellar properties within a self-consistent stellar evolutionary framework \citep[e.g.,][]{Berger20}. The accompanying estimates of stellar masses and radii substantially broaden the scientific applications of the catalog. For instance, stellar masses are essential for characterizing the mass-ratio distribution of binary systems and constraining their formation mechanisms \citep[e.g.,][]{ElBadry19}, while accurate stellar radii are crucial for determining the physical properties of transiting exoplanets \citep[e.g.,][]{Berger18}. Isochrone fitting can also improve surface gravity estimates, particularly for stars whose $\log g$ is not well determined from spectroscopy alone.

Recent advances in large-scale stellar parameter estimation have opened up new opportunities for applying isochrone fitting to unprecedentedly large stellar samples. Traditionally, some of the required input parameters, particularly stellar metallicity, have been derived primarily from conventional spectroscopic surveys (i.e., with spectral resolutions typically of at least $R\sim10^3$). As a result, the number of stars with the complete set of parameters required for isochrone fitting has long been limited by the relatively small sample sizes of these surveys. This limitation is being progressively overcome by new approaches that extend stellar parameter estimation far beyond the samples observed by conventional spectroscopic surveys. One successful example is the estimation of stellar metallicity and other atmospheric parameters from multi-band photometric data, as demonstrated by several recent studies \citep[e.g.,][]{Huang22, Huang23, Huang24, Hbw25, Lux25, Huang26}. 

An even more promising approach that has become available only in recent years is to derive stellar atmospheric parameters from the very-low-resolution ($R\sim40$--150) spectra obtained with the Blue and Red Photometers (BP/RP) onboard \emph{Gaia}, commonly referred to as XP spectra \citep{Carrasco21, DeAngeli22}. With the third data release of \emph{Gaia} (DR3), mean XP spectra became available for approximately 220 million sources \citep{DeAngeli22}. Several studies have since exploited these data to derive stellar atmospheric parameters, including $T_{\rm eff}$, $\log g$, and $\mathrm{[Fe/H]}$ (or $\mathrm{[M/H]}$), for hundreds of millions of stars. For example, \citet{Andrae23} employed an XGBoost-based approach to estimate stellar atmospheric parameters for approximately 175 million stars with \emph{Gaia} DR3 XP spectra. Using a forward-modeling method, \citet{Zhangxy23} derived stellar atmospheric parameters together with extinction estimates for the full \emph{Gaia} DR3 XP sample. More recently, the fourth data release of \emph{Gaia} (DR4) has substantially expanded the XP sample. Based on 66 months of observations, \emph{Gaia} DR4 provides mean XP spectra for approximately 1.8 billion sources, an eightfold increase over DR3, extending the magnitude coverage down to $G\sim21$ \citep{GaiaDR4, DeAngeli26}. Beyond the substantial increase in sample size, \emph{Gaia} DR4 offers improved XP spectral calibration and higher astrometric precision in both parallaxes and proper motions \citep{DeAngeli26,Hernandez26}.

To fully exploit the information contained in these spectra, \citet{ZhaoXS26} introduced SpecCLIP, a framework that employs contrastive learning to align stellar spectra from different spectroscopic surveys and thereby improve downstream tasks such as stellar parameter estimation (see Section~\ref{s21}). Building on this framework, Gu et al. (Paper I, submitted) applied SpecCLIP to \emph{Gaia} DR4 XP spectra and constructed a catalog of stellar atmospheric parameters and chemical abundances, together with estimates of the reddening in the \emph{Gaia} $G_{\rm BP}-G_{\rm RP}$ color. Extensive comparisons with independent spectroscopic measurements and literature values for stellar clusters demonstrate that the metallicity and reddening estimates from the SpecCLIP catalog are highly reliable and generally superior to those from previous \emph{Gaia} XP parameter catalogs (see Paper I for details).

The improved stellar parameter estimates enabled by the \emph{Gaia} DR4 XP SpecCLIP catalog allow for more reliable stellar age determination through isochrone fitting. In this work, we derive stellar ages for nearly the entire SpecCLIP sample using a Bayesian isochrone-fitting approach. Within the same framework, we simultaneously estimate initial stellar masses and radii and provide isochrone-based estimates of effective temperatures and surface gravities. Building on the \emph{Gaia} DR4 SpecCLIP catalog, this work presents one of the largest catalogs of stellar ages, initial masses, and radii, providing a valuable resource for studies of Galactic formation and evolution as well as stellar astrophysics.

This paper is structured as follows. In Section 2, we briefly introduce the SpecCLIP framework and describe the data selection and preprocessing procedures. Section 3 presents the full isochrone-fitting process. Section 4 presents the resulting stellar parameters, validates their reliability, and examines the impact of the choice of isochrone model. Section 5 examines the age–metallicity distribution of the recommended sample, and Section 6 summarizes our main conclusions.

\section{Data}
\subsection{Brief Introduction to SpecCLIP}
\label{s21}
The core idea of the SpecCLIP framework, i.e., Contrastive Language–Image Pretraining for stellar spectra, is to learn cross-instrument representations that align spectra obtained from different surveys within a shared embedding space. When applied to \emph{Gaia} XP spectra, SpecCLIP enables their alignment with spectra from traditional spectroscopic surveys, such as the Large Sky Area Multi-Object Fiber Spectroscopic Telescope (LAMOST) survey \citep{Luo15}, the Apache Point Observatory Galactic Evolution Experiment (APOGEE) \citep{Majewiski17}, and the Dark Energy Spectroscopic Instrument (DESI) \citep{DESI26}. These latter surveys provide substantially higher spectral resolution than \emph{Gaia} XP and therefore contain much richer physical information. Once trained, the model projects \emph{Gaia} XP spectra into this shared embedding space, allowing them to leverage representations informed by higher-resolution spectra and thereby enriching the information available for downstream analysis. Please refer to \cite{ZhaoXS26} for a more detailed description of SpecCLIP.

The \emph{Gaia} DR4 XP SpecCLIP catalog used in this work is constructed using the above framework, which aligns \emph{Gaia} DR3 XP spectra with LAMOST LRS spectra. First, two encoders are independently trained in an unsupervised manner on LAMOST LRS and \emph{Gaia} DR3 XP spectra, respectively, to learn their spectral representations. The resulting embeddings are then fed into two separate projection networks, which are trained using a CLIP-style contrastive loss to align the projected embeddings of paired spectra in a common embedding space. Compared with a \emph{Gaia} DR3 XP-only representation, the aligned \emph{Gaia} DR3 XP representation is informed by LAMOST LRS spectra through cross-modal alignment.

Although the change in the XP basis functions from \emph{Gaia} DR3 to DR4 introduces slight differences in the reconstructed spectral shapes, the underlying physical information remains largely unchanged. Our tests demonstrate that the pretrained XP model generalizes well to DR4 XP spectra, enabling accurate stellar parameter estimation without retraining the encoder or repeating the cross-modal alignment. We therefore directly apply the pretrained XP encoder and projection network to DR4 XP spectra, keeping their weights fixed. Only the downstream multilayer perceptrons (MLPs) are retrained using the projected XP embeddings and their corresponding reference stellar parameter labels from the literature to estimate stellar parameters for the \emph{Gaia} DR4 XP sample.

The training set used for parameter estimation includes stars from LAMOST DR11 \citep{Luo15} and APOGEE DR17 \citep{Abdurrouf22}. For surface gravity estimation, the training labels are drawn primarily from \emph{Kepler} asteroseismic measurements \citep{Li22} and APOGEE DR17. For metallicity estimation, the training set is further augmented with metal-poor stars from several datasets, including the PASTEL and SAGA compilations assembled by \citet{Huang24}, the LAMOST/Subaru very metal-poor sample \citep{LiHN22}, and ultra-metal-poor star samples from \citet{Sestito19}. To improve the coverage of the cool-star regime, we supplement the training sets for $T_{\rm eff}$, $\log g$, and metallicity with M dwarfs and M giants from the LAMOST DR13 low-resolution M-star catalog \citep{SCDu24}. The reddening training set is also extended to include M dwarfs with $E(G_{\rm BP}-G_{\rm RP})$ estimates from \citet{SCShen22}. 

Benefiting from the richer information encoded in its embeddings and the larger training set used for parameter estimation, SpecCLIP provides better metallicity and reddening estimates than other \emph{Gaia} XP-based methods, as illustrated by tests presented in Paper I.

\subsection{Data Adoption and Processing}

In this work, we adopt stellar metallicities (as traced by the iron abundance, $\mathrm{[Fe/H]}$) and $\alpha$-element abundances ($\mathrm{[\alpha/Fe]}$) from the SpecCLIP catalog (Paper I), together with intrinsic colors and absolute magnitudes derived from \emph{Gaia} DR4 photometry, reddening estimates $E(G_{\rm BP}-G_{\rm RP})$ from Paper I, and stellar distances.

For stellar distances, we adopt the estimates from Deng et al. (Paper II, submitted), who employ a Bayesian framework based on \emph{Gaia} DR4 parallaxes corrected for zero-point offsets following \citet{Lindegren26}. Specifically, stars are broadly classified into thin-disk, thick-disk, and halo populations according to their locations in the $\mathrm{[Fe/H]}$--$[\alpha/\mathrm{Fe}]$ plane, using chemical abundances from the SpecCLIP catalog. The three-dimensional stellar density distribution of each Galactic component is then used to construct a population-dependent distance prior. Further details of the distance estimation procedure are provided in Paper II.

Considering that the extinction coefficients depend on both $T_{\rm eff}$ and $E(B-V)$, we iteratively determine $E(B-V)$ and the extinction coefficients for the $G_{\rm BP}-G_{\rm RP}$ color and the $G$ band for each star, using the reddening $E(G_{\rm BP}-G_{\rm RP})$ and effective temperature $T_{\rm eff}$ from the SpecCLIP catalog as inputs. The relations between the extinction coefficients, $T_{\rm eff}$, and $E(B-V)$ are adopted from \citet{Zhang23}. Once $E(B-V)$ and the extinction coefficients are obtained, the extinction in the $G$ band is computed, and the absolute $G$-band magnitude is subsequently derived using the distance estimates from Paper II. The intrinsic color $(G_{\rm BP}-G_{\rm RP})_0$ is obtained by directly subtracting the catalog-provided reddening from the observed color.

\begin{figure}
    \centering
    \includegraphics[width=0.5\textwidth]{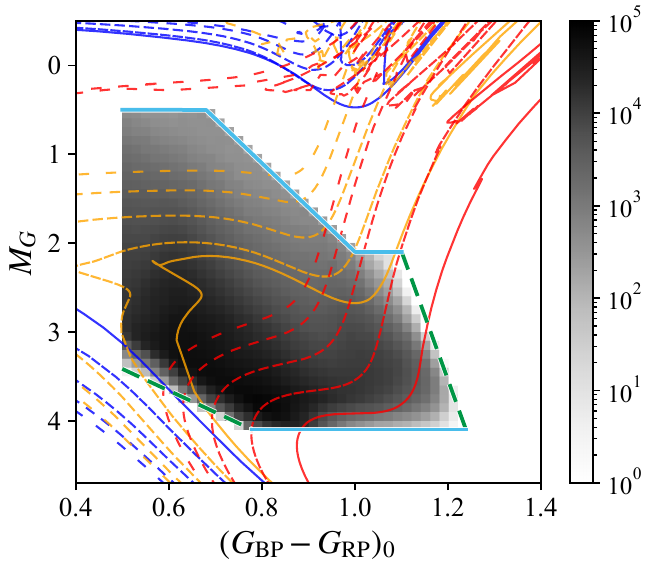}
    \caption{The color--magnitude distribution of our recommended sample is shown in grey. Several \texttt{MIST} isochrones used in this work are overlaid for reference. The displayed isochrones correspond to ages of 0.5 Gyr (blue), 2.5 Gyr (orange), and 12.5 Gyr (red). Different line styles denote the initial metallicity, ranging from $\mathrm{[Fe/H]}_{\mathrm{init}}=-2.0$ (most widely dashed) to $\mathrm{[Fe/H]}_{\mathrm{init}}=0.0$ (solid), in steps of $0.5$ dex. The green dashed lines indicate the outer envelope of the metallicity-dependent selection boundaries for MSTO and subgiant stars. The sky-blue solid lines indicate the additional cuts defined by Equation~(1) and $M_G<4.1$, imposed to minimize contamination from horizontal-branch stars and main-sequence outliers.}
    \label{fig:F1}
\end{figure}

\subsection{Data selection}
\label{sec:data_selection}
As an initial data-quality selection, we apply a signal-to-noise ratio (S/N) cut to the \emph{Gaia} XP spectra. The mean S/N (\texttt{xp\_snr\_mean}) is defined as the average of the median S/N values over the wavelength ranges of 400--630~nm and 650--900~nm for the BP and RP spectra, respectively (see Paper I for details). Following Paper I, we require $\texttt{xp\_snr\_mean}>10$.

This basic quality cut alone does not guarantee reliable age estimates, given the uncertainties in the input parameters and the intrinsic limitations of isochrone fitting. We therefore define a more stringently selected subsample, hereafter referred to as the recommended sample. The selection is guided by two considerations: (i) ensuring the reliability of the input stellar parameters from the SpecCLIP catalog, and (ii) identifying stars whose ages can be reliably constrained through isochrone fitting. The detailed selection criteria are described below.

Validation tests presented in Paper I show that the estimates of $\mathrm{[Fe/H]}$, $\mathrm{[\alpha/Fe]}$, and $E(G_{\rm BP}-G_{\rm RP})$ from the SpecCLIP catalog exhibit good agreement with independent reference values for stars with $\texttt{xp\_snr\_mean}>60$. We therefore adopt this S/N threshold for our recommended sample to ensure the reliability of the stellar parameters provided by SpecCLIP. We further require stars to have a renormalized unit weight error ($\mathrm{RUWE}$) of less than 1.4 to ensure the quality of the astrometric solutions. In addition, following previous studies based on \emph{Gaia} XP spectra \citep[e.g.,][]{Nizovkina25}, we require stars to have intrinsic colors $(G_{\rm BP}-G_{\rm RP})_0>0.5$. This color cut serves two purposes. First, metal absorption features become weaker in bluer (hotter) stars, making metallicity determinations from photometric data or very-low-resolution spectra such as \emph{Gaia} XP spectra less reliable. This limitation is also highlighted in Paper I, which cautions that the SpecCLIP metallicity estimates may be unreliable for stars with $T_{\rm eff}\gtrsim8000\,\mathrm{K}$. Second, this criterion also helps exclude a substantial fraction of blue stragglers, whose evolutionary histories are often affected by binary interactions or stellar mergers and whose ages therefore cannot be reliably determined through single-star isochrone fitting.

Having selected stars with reliable input stellar parameters, we next select stars for which isochrone fitting is expected to provide the most reliable age estimates. From the distribution of the isochrone grids, stellar ages can be determined most reliably for main-sequence turn-off (MSTO) and subgiant stars, where neighbouring isochrones are well separated. Accordingly, our recommended sample includes only MSTO and subgiant stars. These stars are selected according to their positions in the intrinsic color--absolute magnitude diagram constructed from the absolute $G$ magnitude and $(G_{BP}-G_{RP})_{0}$ color. Because the locations of the MSTO and subgiant regions depend on metallicity, we divide the sample into metallicity bins with a width of 0.05 dex and define the corresponding selection regions separately for each bin. In practice, following a similar approach to that of \citet{Xiang22}, we select MSTO and subgiant stars by defining two inclined straight lines in the intrinsic color--absolute magnitude diagram for each metallicity bin (green dashed lines in Figure~\ref{fig:F1}). Stars located between these two lines are selected as MSTO and subgiant stars. The parameters defining these selection boundaries for each metallicity bin will be provided together with our result. We then apply additional cuts to minimize contamination from regions where the subgiant and horizontal branches strongly overlap and to exclude main-sequence outliers that may enter our selection owing to measurement uncertainties (strong cuts, sky-blue solid lines in Figure~\ref{fig:F1}). Specifically, defining $C\equiv(G_{\mathrm{BP}}-G_{\mathrm{RP}})_0$, we retain only stars with $M_{\mathrm{cut}}(C)<M_G<4.1$, where
\begin{equation}
M_{\mathrm{cut}}(C)=
\begin{cases}
0.5,    & C \leq 0.68, \\
5C-2.9, & 0.68 < C < 1.0, \\
2.1,    & C \geq 1.0.
\end{cases}
\end{equation} 
Our recommended sample contains 10,266,976 stars. Figure~\ref{fig:F1} shows the resulting recommended sample in the color--absolute magnitude diagram. 

Although we recommend the selected sample for general applications requiring reliable stellar ages, we provide age estimates for nearly all stars satisfying the basic quality criterion of \texttt{xp\_snr\_mean} $>10$. This inclusive approach maximizes the scientific utility of the catalog and allows users to adopt selection criteria tailored to their specific scientific goals.

\section{Isochrone Fitting}
We estimate stellar ages using a Bayesian isochrone-fitting approach. In this framework, the theoretical isochrone models are parameterized by three stellar parameters: age $\tau$, initial mass $m$, and metallicity $Z$ (or $\mathrm{[M/H]}$). For a given set of model parameters $(\tau,m,Z)$, the isochrone models provide the corresponding observables, including the intrinsic color and absolute magnitude. The posterior probability distribution of $(\tau,m,Z)$ for each individual star is obtained using Bayes' theorem:
\begin{equation}
    P(\tau,m,Z)\propto P_{0}(\tau,m,Z)L(\tau,m,Z),
\end{equation}
where $P_{0}(\tau,m,Z)$ and $L(\tau,m,Z)$ denote the prior distribution and likelihood function, respectively. Following previous works \citep{Huang22, Zhang25}, we adopt flat priors for age and metallicity, while the prior on initial stellar mass follows the Salpeter initial mass function (IMF; \citealt{Salpeter55}). The resulting joint prior is therefore
\begin{equation}
    P_0(\tau,m,Z)\propto m^{-2.35}.
\end{equation}
The likelihood is constructed by comparing the predicted observables from the isochrone models with the measured observables of each individual star. Assuming Gaussian uncertainties for the observables, the likelihood can be expressed as:
\begin{equation}
    L=\prod_{i=1}^{3}\left(\frac{1}{\sqrt{2\pi}\sigma_{i}}\right)\times\exp\left(-\frac{\chi^{2}}{2}\right)
\end{equation}
where
\begin{equation}
    \chi^{2}=\sum_{i=1}^{3}\left(\frac{O_{i}-I_{i}(\tau,m,Z)}{\sigma_{i}}\right)^{2}
\end{equation}
Here, $O_{1}$ to $O_{3}$ represent the three observables: color, magnitude, and metallicity, and $\sigma_{1}$ to $\sigma_{3}$ are the corresponding uncertainties of these observables. The $I_{i}(\tau,m,Z)$ are the predicted values of these three observables from the isochrone models.

For the theoretical stellar models, we adopt version 2.5 of the MESA Isochrones and Stellar Tracks (\texttt{MIST}; \citealt{Choi16, Dotter26}). The isochrone grids are generated using the online \texttt{MIST} interface. Our isochrone grid covers initial metallicities of $\mathrm{[Fe/H]}_{\rm init}=-2.2$ to $+0.5$~dex at intervals of 0.05~dex, and stellar ages of 0.1--19.9~Gyr. The age grid has a finer spacing of 0.1~Gyr at ages below 1.3~Gyr and a spacing of 0.2~Gyr at older ages. Following previous studies \citep{Nataf24, Boin26}, we neglect the effects of stellar rotation by adopting isochrone models with $v/v_{\mathrm{crit}}=0$. To eliminate the contribution of old horizontal-branch models to the posterior age distributions of subgiant stars occupying similar regions of the color--magnitude diagram, we exclude all isochrone points corresponding to evolutionary stages beyond the red giant branch (RGB). Consequently, all core helium-burning stars, including red clump stars, are not considered in our isochrone fitting.

The observables adopted in our isochrone fitting are the intrinsic color $(G_{\mathrm{BP}}-G_{\mathrm{RP}})_0$, the absolute magnitude $M_G$, and the overall metallicity $\mathrm{[M/H]}$. As described in the previous section, the intrinsic colors and absolute magnitudes of our sample stars are derived by combining \emph{Gaia} DR4 photometry with the reddening and distance estimates from Paper I and Paper II, respectively. For the theoretical models, to ensure consistency with the \emph{Gaia} DR4 photometric system, we apply bolometric corrections to the \texttt{MIST} isochrones using the online \texttt{YBC} database \citep{Chen19}. Specifically, we use the stellar atmospheric parameters and luminosity at each isochrone grid point as inputs to obtain the corresponding absolute magnitudes in the \emph{Gaia} DR4 $G$, $G_{\mathrm{BP}}$, and $G_{\mathrm{RP}}$ passbands.

As for the metallicity adopted in our isochrone fitting, we use the overall metallicity $\mathrm{[M/H]}$ instead of the iron abundance $\mathrm{[Fe/H]}$ alone. This is because stellar opacity, which affects the predicted stellar colors and magnitudes, depends on the combined contributions of all metals. We therefore calculate $\mathrm{[M/H]}$ for both our sample stars and the isochrone models using the relation adopted from \citet{SC05}:
\begin{equation}
[\mathrm{M/H}] = [\mathrm{Fe/H}] +
\log_{10}\!\left(0.694 \times 10^{[\alpha/\mathrm{Fe}]} + 0.306\right).
\end{equation}
We combine the $\mathrm{[Fe/H]}$ and $[\alpha/\mathrm{Fe}]$ estimates from SpecCLIP into an overall metallicity, $\mathrm{[M/H]}$, and apply the same conversion to the initial chemical abundances of the \texttt{MIST} v2.5 models. Given the relatively coarse sampling in $[\alpha/\mathrm{Fe}]$ of the isochrone grids, we select the grid with the closest $[\alpha/\mathrm{Fe}]$ to the observed value for each star and perform the subsequent Bayesian inference using $\mathrm{[M/H]}$ as the metallicity constraint. We note that the \texttt{MIST} stellar models include atomic diffusion \citep[e.g.,][]{Thoul94}, which causes the surface iron abundance to deviate from its initial value during stellar evolution. Nevertheless, given the uncertainties associated with the efficiency and overall impact of atomic diffusion, we adopt the initial iron abundance when calculating the model metallicities.

The uncertainties of these observables are estimated as follows. The uncertainties in the intrinsic colors and absolute magnitudes are derived by propagating the uncertainties in the \emph{Gaia} DR4 photometry, the distances estimated in Paper II, and the reddening corrections. For the reddening uncertainty, we add an uncertainty floor of $0.02\,\mathrm{mag}$ in quadrature to the uncertainty in $E(G_{\mathrm{BP}}-G_{\mathrm{RP}})$ estimated in Paper I. The uncertainties in the overall metallicities $\mathrm{[M/H]}$ are obtained by propagating the uncertainties in $\mathrm{[Fe/H]}$ and $\mathrm{[\alpha/Fe]}$ provided by Paper I. The resulting metallicity uncertainties are generally comparable to or slightly smaller than $0.1\,\mathrm{dex}$, consistent with the typical precision reported in other \emph{Gaia} XP metallicity studies \citep[e.g.,][]{Andrae23}.

For each individual star, we marginalize the joint posterior probability distribution $P(\tau,m,Z)$ over the initial stellar mass and metallicity dimensions to derive the marginalized posterior probability distribution of stellar age, $P(\tau)$, following the method described in \citet{Jorgensen05}. Similarly, the posterior probability distribution of the initial stellar mass, $P(m)$, is obtained by marginalizing $P(\tau,m,Z)$ over age and metallicity. We also derive the posterior distributions of stellar radius, surface gravity, and effective temperature by weighting the corresponding values at each isochrone grid point by its posterior probability. For all five parameters, we adopt the medians of their respective posterior distributions as our estimates and use the 16th and 84th percentiles to characterize their uncertainties.

We note that the stellar masses reported in our catalog are initial stellar masses. Users may estimate current stellar masses from the surface gravities and radii provided in our catalog using the relation $M=gR^2/G$, where $G$ is the gravitational constant. Since substantial mass loss in low-mass stars is generally expected to occur only near the tip of the RGB \citep[e.g.,][]{Miglio12}, the differences between initial and current stellar masses are actually smaller than the typical mass uncertainties for the vast majority of stars in our sample.

\section{Isochrone Results and Validation}

\begin{figure*}[t]
    \centering
    \includegraphics[width=\textwidth]{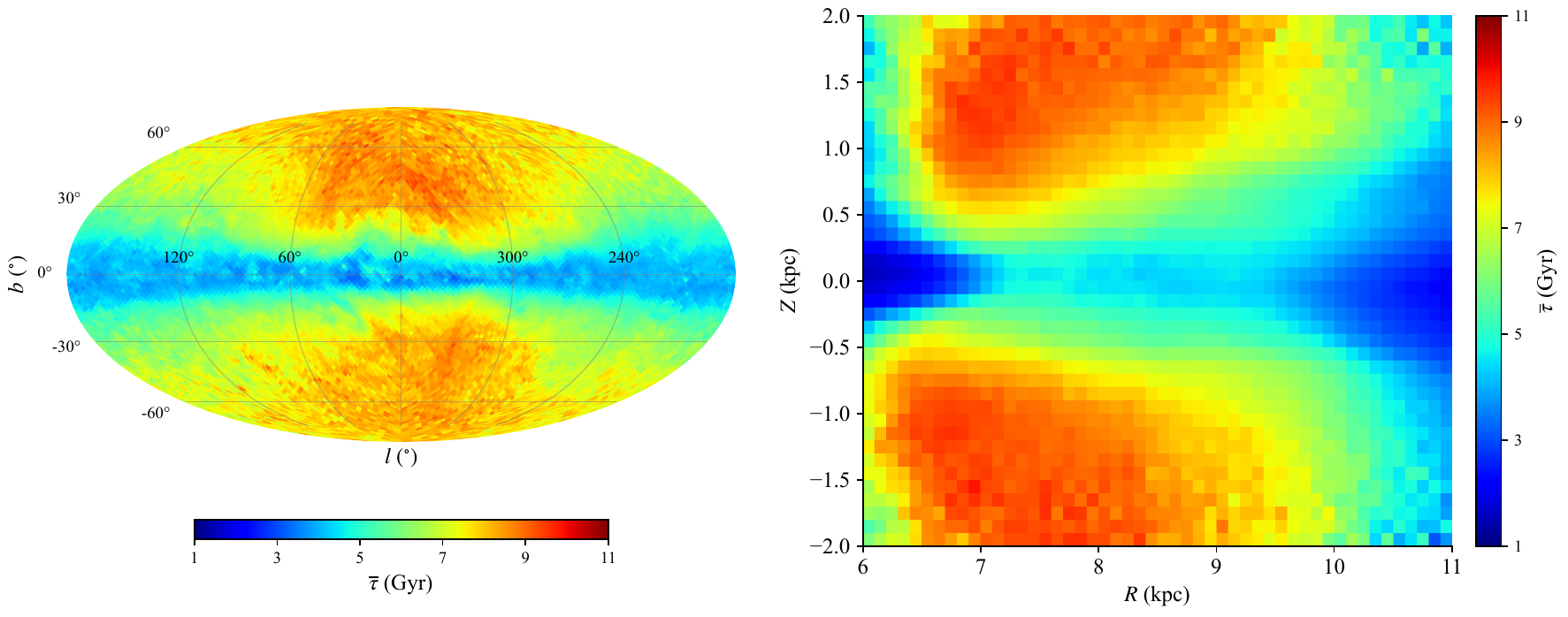}
    \caption{Left panel: \textit{HEALPix}-binned spatial age map of the recommended sample in the $l$--$b$ plane, with each bin color-coded by its mean stellar age. As expected, stars at low Galactic latitudes are predominantly younger, while older stars are more prevalent at high Galactic latitudes. Right panel: Spatial age map of the recommended sample in the $R$--$Z$ plane, with colors indicating the mean stellar age in each spatial bin. In the solar neighborhood, younger stars are concentrated near the Galactic mid-plane ($Z\sim0$), whereas older stars dominate at larger vertical distances. The apparently younger stellar populations at both smaller and larger Galactocentric radii near the Galactic mid-plane are likely largely attributable to selection effects.}
    \label{fig:F2}
\end{figure*}

Using the stellar parameters from the \emph{Gaia} DR4 XP SpecCLIP catalog, we derive stellar ages for more than 360 million stars through isochrone fitting, along with initial stellar masses, radii, and isochrone-based effective temperatures and surface gravities. Even after applying the more stringent selection criteria for the recommended sample, which is restricted to MSTO and subgiant stars with $\texttt{xp\_snr\_mean}>60$ and $\mathrm{RUWE}<1.4$, we retain more than 10 million stars. This recommended sample is not only larger than almost any other currently available stellar age dataset, but also provides relatively well-constrained metallicities and ages, highlighting the combination of sample size and quality enabled by the extensive stellar parameter coverage of the SpecCLIP catalog.

Stellar ages are the primary focus of this work. We first evaluate the performance of our age measurements. For this purpose, we focus on the recommended sample rather than assessing the full sample as a whole. This is because age uncertainties from isochrone fitting depend strongly on stellar evolutionary stages. In particular, many stars in the full sample (e.g., main-sequence stars) suffer from large intrinsic age uncertainties owing to the limited age sensitivity of their locations in the color--magnitude diagram. Consequently, an assessment of the full sample as a whole would be dominated by stars with intrinsically weak age constraints. By focusing on the recommended sample, we obtain a more realistic assessment of the performance of our age measurements for stars whose ages can be reliably constrained through isochrone fitting.

Before presenting the validation tests, we first summarize the basic properties of the recommended sample. The spatial distribution of stellar ages for the recommended sample is shown in Figure~\ref{fig:F2}. The young thin disk is clearly traced by young stars concentrated at low Galactic latitudes, whereas the older stellar population at higher Galactic latitudes reflects a combination of the dynamically heated thin disk, the thick disk, and the halo. Note that the apparent excess of young stars near the Galactic mid-plane at $R\gtrsim10-11\ \mathrm{kpc}$ in the right panel of Figure~\ref{fig:F2} is likely largely attributable to selection effects. At large heliocentric distances, the magnitude-limited sample preferentially includes intrinsically luminous stars, thereby biasing the observed population toward younger ages. Overall, the observed spatial distribution agrees well with our expectations, providing further confidence in the reliability of the derived stellar ages.

\begin{figure}
    \centering
    \includegraphics[width=0.48\textwidth]{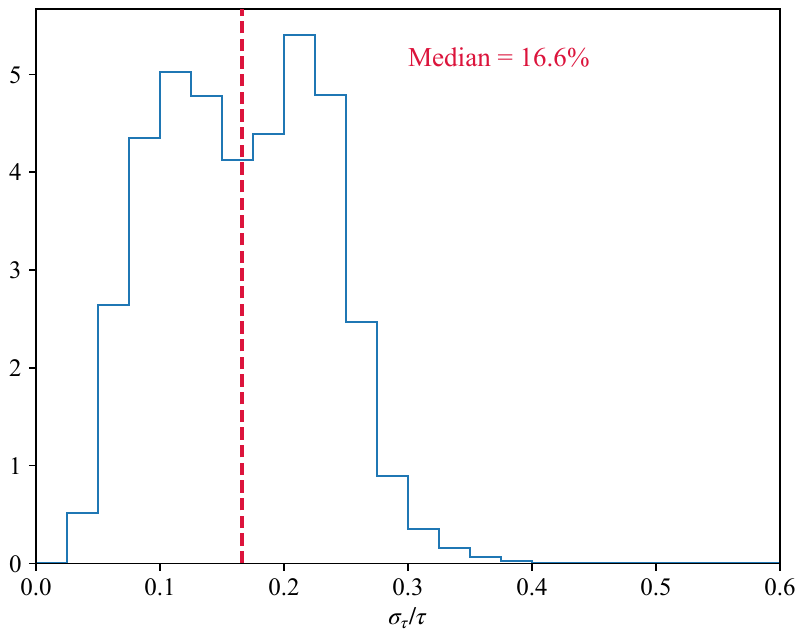}
    \caption{Distribution of relative age uncertainties for the recommended sample. The majority of stars have relative age uncertainties better than $30\%$. The red dashed line indicates the median relative age uncertainty of $16.6\%$.}
    \label{fig:F3}
\end{figure}

Figure~\ref{fig:F3} shows the distribution of the relative age uncertainties for the recommended sample. The median relative age uncertainty is approximately $17\%$. Since the posterior age distributions generally yield asymmetric uncertainties corresponding to the 16th and 84th percentiles, throughout this work we characterize the age uncertainty using the following symmetrized definition:
\begin{equation}
\sigma_{\tau}=\frac{1}{2}(\sigma_{\mathrm{high}}+\sigma_{\mathrm{low}}).
\end{equation}

In the following sections, we first assess the performance of our age estimates through a series of validation tests based on the recommended sample. We then evaluate the reliability of the initial stellar masses, radii, effective temperatures, and surface gravities derived through isochrone fitting. Finally, we investigate the impact of the choice of isochrone model on the derived stellar parameters.

\subsection{Age validation through \citet{Xiang25}}

\citet{Xiang25} presented a catalog of subgiant stars selected from LAMOST DR7 \citep{Cui12, ZhaoG12}. This catalog contains approximately 300,000 subgiants with reliable age estimates derived from isochrone fitting. The stellar atmospheric parameters used in their isochrone fitting, including metallicity $\mathrm{[Fe/H]}$ and effective temperature $T_{\rm eff}$, were obtained from LAMOST DR7 spectra using the data-driven Payne (DD-Payne) approach \citep{Xiang19}. The large sample size and the reliable age estimates make this catalog an excellent benchmark for validating our age measurements.

\begin{figure}
    \centering
    \includegraphics[width=0.49\textwidth]{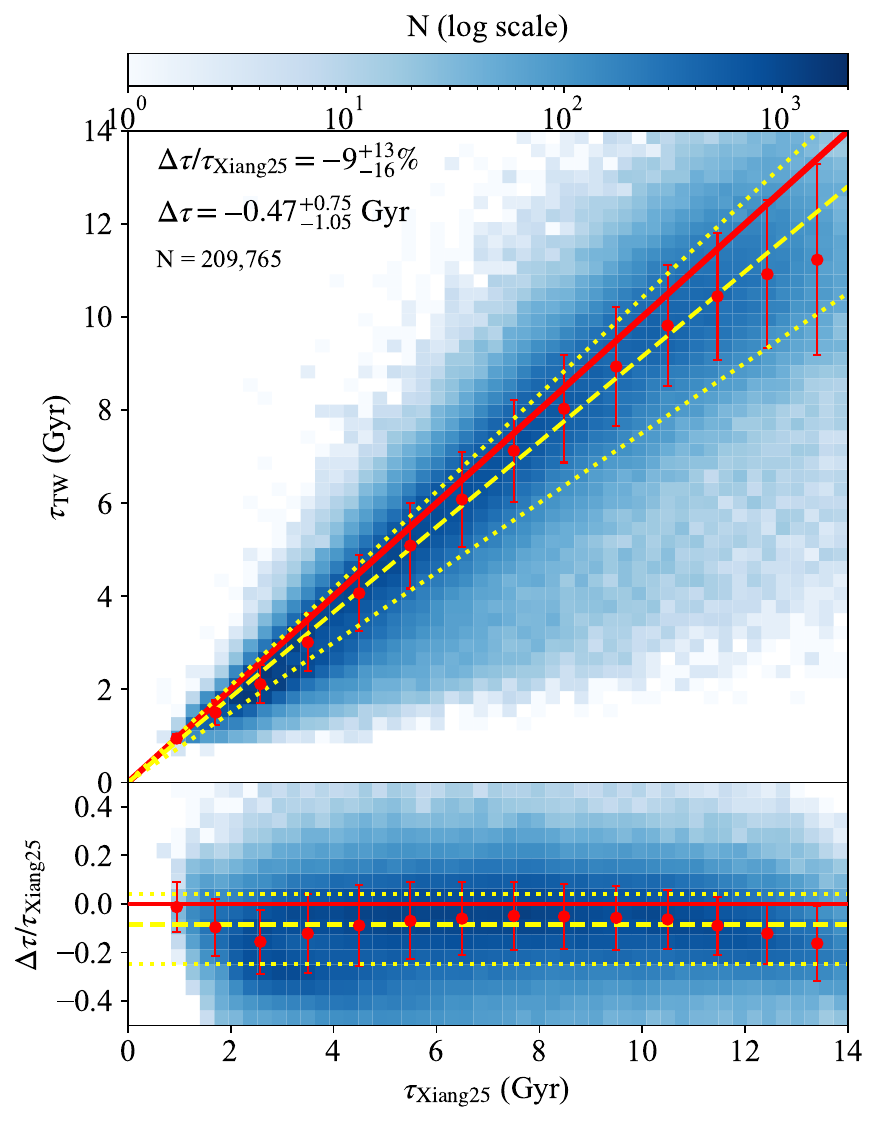}
    \caption{Comparison of the stellar ages derived in this work with those from \citet{Xiang25} for the approximately 210,000 stars in common. The upper panel shows the direct age comparison, while the lower panel presents the relative age differences as a function of the ages from \citet{Xiang25}. Red points show the median values in bins defined by the ages from \citet{Xiang25}, with error bars indicating the scatter within each bin. The red solid lines mark the one-to-one relation in the upper panel and zero relative age difference in the lower panel. The yellow dashed and dotted lines represent the median and the 16th and 84th percentiles of the relative age difference distribution, corresponding to $\tau_{\mathrm{TW}}=0.91\,\tau_{\mathrm{Xiang25}}$, $\tau_{\mathrm{TW}}=0.75\,\tau_{\mathrm{Xiang25}}$, and $\tau_{\mathrm{TW}}=1.04\,\tau_{\mathrm{Xiang25}}$, respectively. Overall, the ages derived in this work show good agreement with those reported by \citet{Xiang25}.}
    \label{fig:F4}
\end{figure}

By cross-matching our recommended sample with the subgiant sample from \citet{Xiang25}, we obtain a common sample of approximately 210,000 stars. The comparison between the stellar ages derived in this work and those reported by \citet{Xiang25} is shown in Figure~\ref{fig:F4}. Overall, our age estimates exhibit good agreement with those from \citet{Xiang25}. The median relative age difference, defined as $\Delta = (\tau_{\mathrm{TW}} - \tau_{\mathrm{Xiang25}})/\tau_{\mathrm{Xiang25}}$, is approximately $-9\%$, with a scatter of about 15\%. The median age offset is $-0.47_{-1.05}^{+0.75}$ Gyr. This agreement indicates that stellar ages inferred from \emph{Gaia} XP spectra are consistent with those obtained from high-quality spectroscopic surveys, while extending age measurements to a substantially larger sample.

\begin{figure*}[t]
    \centering
    \includegraphics[width=\textwidth]{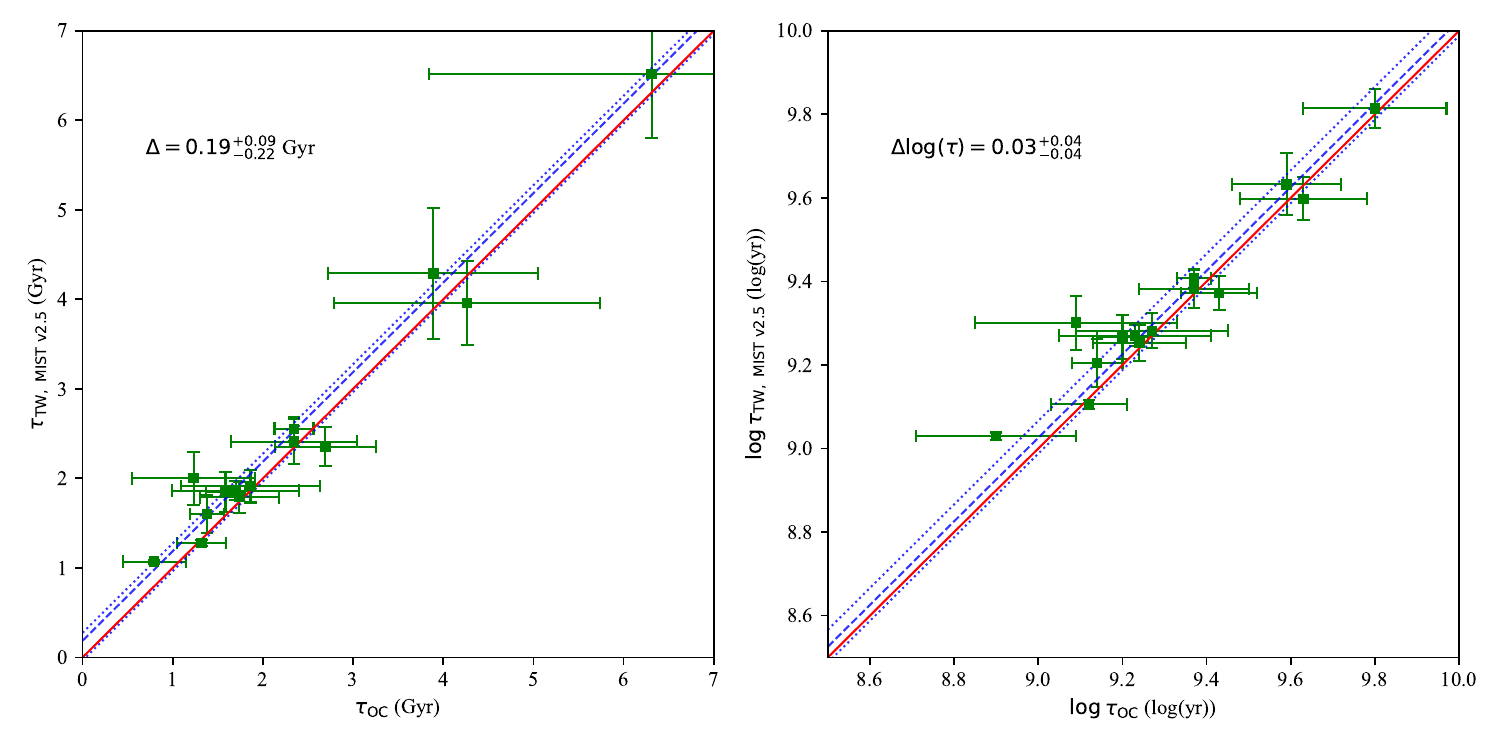}
    \caption{Comparison between the median ages of the selected members derived in this work and the OC ages reported in the literature for the 14 selected OCs. The left panel shows the comparison on a linear age scale, while the right panel presents the comparison on a logarithmic age scale ($\log \tau$). The horizontal error bars indicate the uncertainties in the literature ages, and the vertical error bars represent half the difference between the 84th and 16th percentiles of the member age distributions. The red solid line in each panel denotes the one-to-one relation ($y=x$). The blue dashed lines indicate the median age difference, while the blue dotted lines mark the 16th and 84th percentiles of the difference distribution.}
    \label{fig:F5}
\end{figure*}

\begin{figure*}
    \centering
    \includegraphics[width=\textwidth]{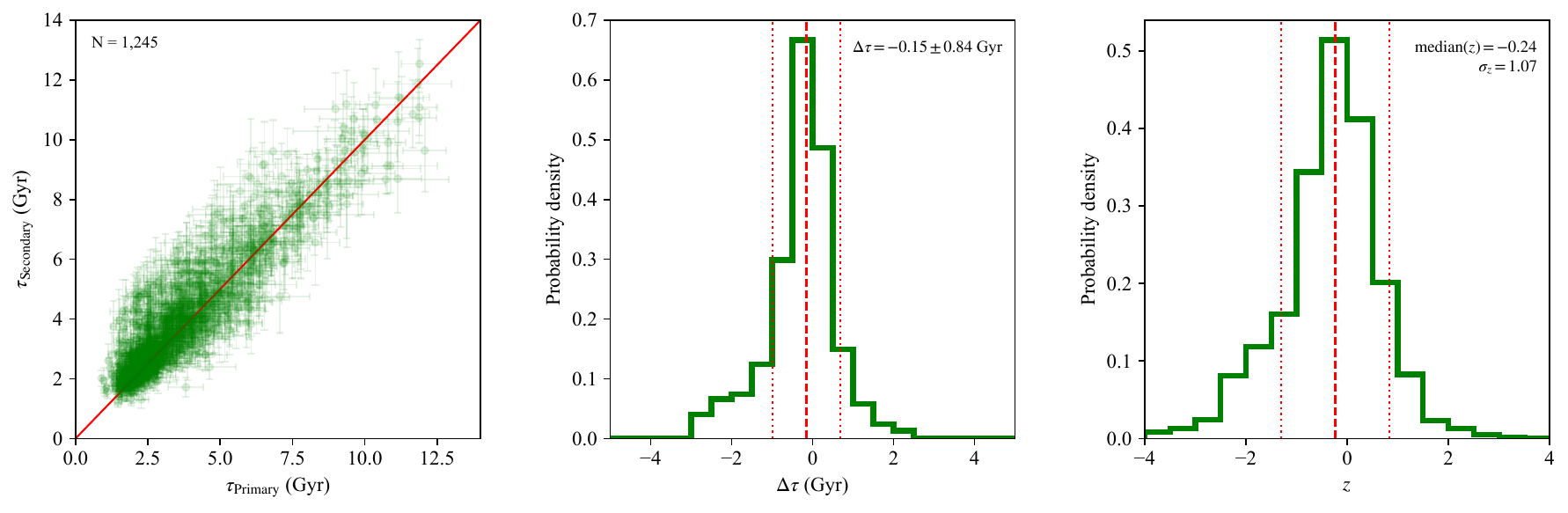}
    \caption{Left panel: Comparison of the independently derived ages of the primary and secondary components of the 1,245 wide-binary systems in our recommended sample. The red solid line indicates the one-to-one relation, and the error bars represent the corresponding age uncertainties. Middle panel: Distribution of the age differences between the binary components, defined as $\Delta\tau=\tau_1-\tau_2$. Right panel: Distribution of the uncertainty-normalized age difference, $z$, defined in Equation~\ref{eq:binary_z}. The red dashed and dotted lines in the middle and right panels indicate the median and the median plus and minus one standard deviation, respectively. Binary pairs rejected by the $3\sigma$ clipping procedure are excluded from all panels.}
    \label{fig:F6}
\end{figure*}

\begin{figure*}[t]
    \centering
    \includegraphics[width=0.9\textwidth]{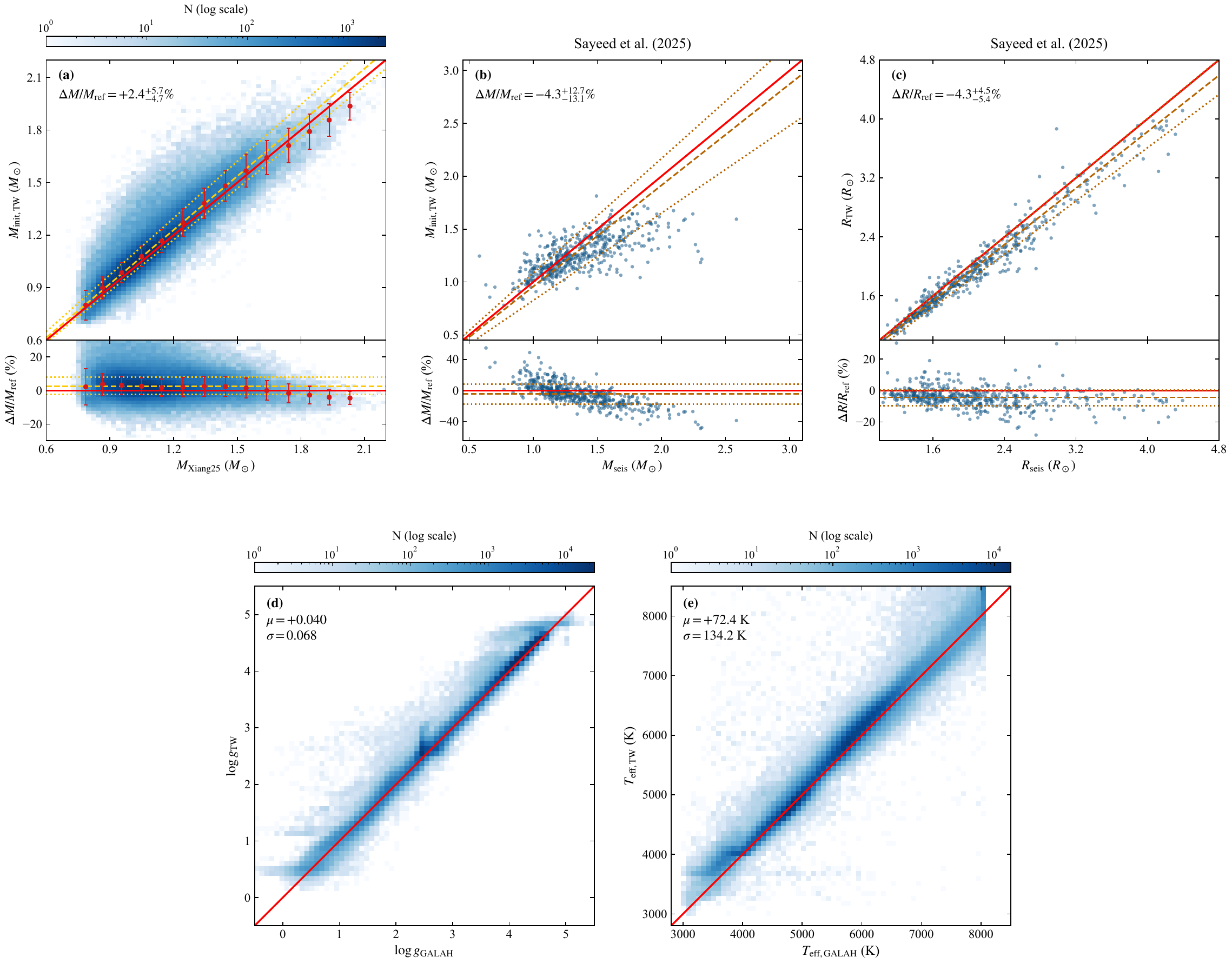}
    \caption{Validation of stellar masses, radii, surface gravities, and effective temperatures derived in this work. Panel (a) compares our initial stellar masses with those from \citet{Xiang25} for the 209,765 stars in common. The red points indicate the median values in bins of the reference mass, with error bars representing the standard deviations within each bin. Panels (b) and (c) compare our stellar masses and radii, respectively, with the asteroseismic estimates from \citet{Sayeed25} for 489 stars in common. The lower subpanels of panels (a)--(c) show the corresponding relative differences, defined as $(X_{\mathrm{TW}}-X_{\mathrm{ref}})/X_{\mathrm{ref}}$, where $X$ denotes stellar mass or radius. The dashed and dotted lines indicate the median and the 16th and 84th percentiles of the relative differences, respectively. Panels (d) and (e) compare the surface gravities and effective temperatures derived through isochrone fitting in this work, respectively, with the spectroscopic estimates from GALAH. The median and standard deviation of the differences relative to GALAH, calculated after one iteration of $3\sigma$ clipping, are indicated in panels (d) and (e). All stars satisfying the sample selection criteria are included in the density distributions. The red solid lines denote the one-to-one relations or zero relative differences.}
    \label{fig:F7}
\end{figure*}

\begin{figure*}
    \centering
    \includegraphics[width=1\textwidth]{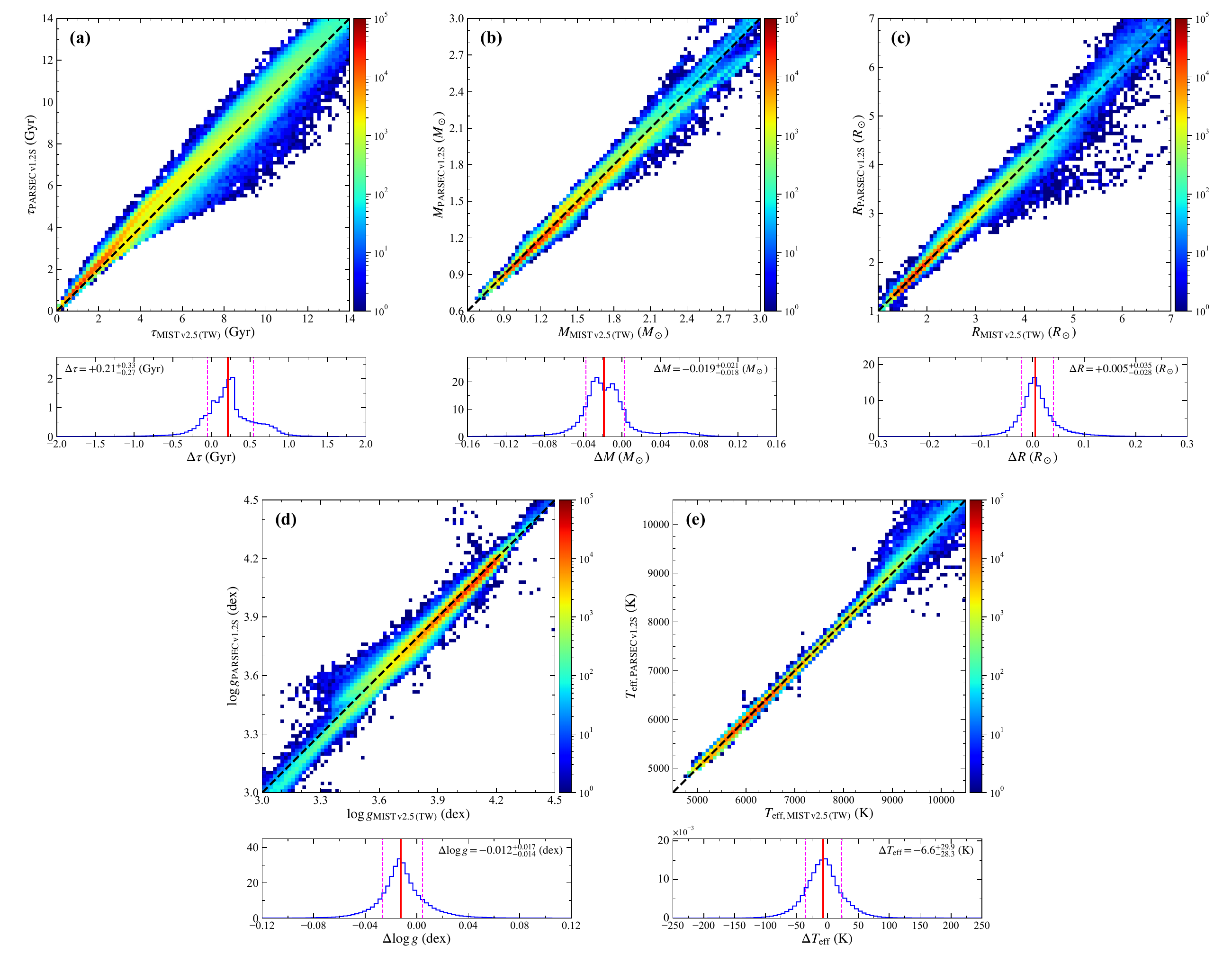}
    \caption{Comparison of stellar parameters derived using the fiducial \texttt{MIST} v2.5 isochrones adopted in this work and the \texttt{PARSEC} v1.2S isochrones. Panels (a)--(e) show the comparisons of stellar ages, initial masses, radii, surface gravities, and effective temperatures, respectively. The upper subpanel of each panel shows the two-dimensional number density distribution on a logarithmic color scale, with the black dashed line indicating the one-to-one relation. The lower subpanel shows the distribution of the corresponding differences, defined as $\Delta X=X_{\mathrm{PARSEC}}-X_{\mathrm{TW}}$. The red solid and magenta dashed vertical lines mark the median and the 16th and 84th percentiles of the difference distribution, respectively. The corresponding values are indicated in each lower subpanel.}
    \label{fig:F8}
\end{figure*}

\begin{figure}
    \centering
    \includegraphics[width=0.45\textwidth]{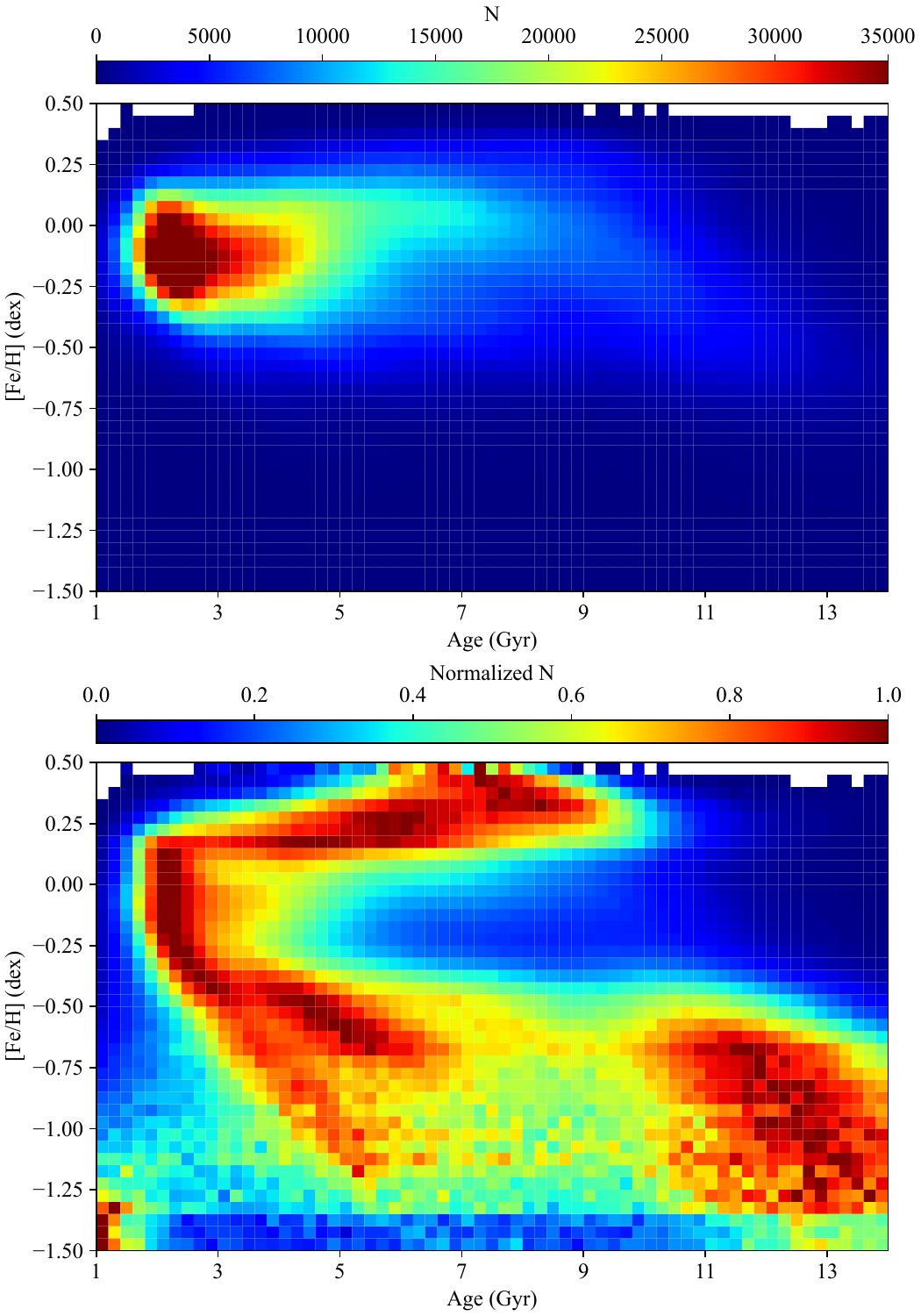}
    \caption{AMD of the recommended sample, including both thin disk and thick disk stars. The upper panel shows the stellar number density, and the lower panel presents the same distribution in a row-normalized form following \citet{Xiang22}. The distribution is dominated by thin disk stars at $\tau \lesssim 8\,\mathrm{Gyr}$ and $-0.5 \lesssim \mathrm{[Fe/H]} \lesssim 0.3$. A slanted boundary at older ages, extending from relatively young ($\sim8$--$9\,\mathrm{Gyr}$), metal-rich populations to older, metal-poor populations, marks the thick disk component. The row-normalized representation clearly reveals the two-branch structure of the thin disk reported by \citet{Xiang22}, along with a distinct thick-disk sequence at old ages. A localized overdensity at ages of $5$--$6\,\mathrm{Gyr}$ and metallicities of $\mathrm{[Fe/H]}\sim-0.5$ to $-0.7$ may be a signature of enhanced star formation triggered by a passage of the Sagittarius dwarf spheroidal galaxy (Sgr dSph).}
    \label{fig:F9}
\end{figure}

\subsection{Age validation through Open Clusters}

Since member stars in an open cluster (OC) are generally considered to be approximately coeval, OCs provide an excellent benchmark for validating stellar age measurements. In this test, we identify an OC member star sample by cross-matching our recommended sample with the \emph{Gaia}-based OC member catalog from \citet{Hunt24}. The reference cluster distances and ages are adopted from \citet{Dias21} and \citet{Netopil16}, respectively.

The member stars are selected according to the following criteria:
\begin{enumerate}
\item The membership probability provided in \citet{Hunt24} is larger than 80\%;

\item The stellar distance adopted in this work is consistent with the reference cluster distance within 30\%, i.e.,
\begin{equation}
    |d_{\mathrm{TW}}-d_{\mathrm{ref}}|<0.3d_{\mathrm{ref}};
\end{equation}

\item The stellar position (RA and Dec) is within twice the half-number radius ($r_{50}$) of the cluster center. The cluster centers and $r_{50}$ values are provided by \citet{Hunt24};

\item The proper motions of the stars in both directions satisfy the $5\sigma$ consistency criterion:
\begin{equation}
    |\mu_{(\mathrm{RA},\mathrm{Dec})}
    -\mu_{(\mathrm{RA},\mathrm{Dec}),\mathrm{OC}}|
    <5\sigma_{\mu_{(\mathrm{RA},\mathrm{Dec}),\mathrm{OC}}},
\end{equation}
where the cluster proper motions are taken from \citet{Hunt24}.
\end{enumerate}

We further refine the selection of MSTO and subgiant stars individually for each cluster based on its color--magnitude diagram. After applying these selection criteria, 14 OCs with at least two remaining member stars are retained for age validation. Figure~\ref{fig:F5} compares the ages of these clusters derived in this work, calculated as the median ages of their selected member stars, with the literature reference ages. Good agreement is again found between the two sets of age estimates. The median difference between the OC ages derived in this work and the reference values is $0.19_{-0.22}^{+0.09}$ Gyr in linear age, corresponding to $0.03_{-0.04}^{+0.04}$ dex in logarithmic age. This test provides an additional validation of the reliability of the stellar age measurements presented in this work.

\subsection{Age validation through wide binaries and accuracy estimates}

Wide binaries provide another valuable benchmark for validating stellar age estimates. Similar to OCs, the two components of a genuine wide binary are expected to have formed from the same molecular cloud and therefore share nearly identical ages and chemical compositions. Consequently, the consistency between the independently derived ages of the two components provides a robust validation of the inferred stellar ages \citep{Shariat25}.

We cross-match our recommended sample with the \emph{Gaia} wide-binary catalog constructed by \citet{El_Badry21} and retain only high-confidence binary systems with $\mathcal{R}<0.1$, where $\mathcal{R}$ is an empirical proxy for the probability of chance alignment. We further require an angular separation greater than $4''$ to mitigate the effects of source blending and underestimated parallax uncertainties at small angular separations \citep{El_Badry21, DeAngeli22}. As demonstrated in Paper~I, the metallicity and extinction estimates provided by the SpecCLIP catalog exhibit good agreement between the two components of wide binaries, providing additional confidence in the subsequent age comparison.

The left panel of Figure~\ref{fig:F6} compares the independently estimated ages of the primary and secondary components for 1,245 wide-binary pairs. Overall, the ages show good agreement despite a moderate level of scatter. The middle panel of Figure~\ref{fig:F6} shows the distribution of the age differences, defined as $\Delta\tau=\tau_1-\tau_2$, with a median of $-0.15$ Gyr and a standard deviation of $0.84$ Gyr.

To quantitatively evaluate the age consistency, we follow \citet{Shariat25} and define the uncertainty-normalized age difference as
\begin{equation}
z=\frac{\tau_{1}-\tau_{2}}
{\sqrt{\sigma_{\tau_1}^{2}+\sigma_{\tau_2}^{2}}},
\label{eq:binary_z}
\end{equation}
where $\tau_{1}$ and $\tau_{2}$ are the age estimates of the primary and secondary stars, respectively, and $\sigma_{\tau_1}$ and $\sigma_{\tau_2}$ are their corresponding age uncertainties. Here we also adopt the symmetrized uncertainty as described above for each star. A $3\sigma$ clipping is applied to the age differences before computing the $z$ distribution.

According to \citet{Shariat25}, a standard deviation of $\sigma_z \simeq 1$ indicates that the age differences between binary components are consistent with the quoted uncertainties, suggesting that the age uncertainties are well calibrated. For the binary pairs in our recommended sample, we obtain a median $z$ of $-0.24$ and a standard deviation of $\sigma_z = 1.07$, as shown in the right panel of Figure~\ref{fig:F6}. The slight negative skewness in both the $\Delta\tau$ and $z$ distributions may be partly attributed to a small number of systems with relatively large age differences that are likely to be unreliable binary candidates upon closer inspection. The close agreement between $\sigma_z$ and unity suggests that our estimated age uncertainties are reasonably well calibrated. Taken together, these results demonstrate that our age estimates are internally consistent and provide an independent validation of the reliability of our stellar age measurements.

\subsection{Validation of Stellar Masses, Radii, Surface Gravities and Effective Temperatures}

To assess the reliability of the stellar masses and radii derived in this work and to evaluate the extent to which isochrone fitting improves the determination of stellar atmospheric parameters, particularly surface gravity, we make use of three reference samples. The first is the subgiant sample from \citet{Xiang25}, which we use to validate our stellar mass estimates. The second is the sample of \emph{Kepler} stars from \citet{Sayeed25}, whose asteroseismically determined masses and radii provide independent benchmarks for both quantities. The third is the high-resolution spectroscopic sample from GALAH DR4 \citep{Buder25}, against which we compare the surface gravities and effective temperatures  derived through isochrone fitting in this work.

For the first comparison, we cross-match our recommended sample with the subgiant sample from \citet{Xiang25}. Unlike stellar ages, however, stellar masses and radii, as well as isochrone-based estimates of surface gravities and effective temperatures, can generally be well constrained over a broader range of stellar evolutionary stages, including the main sequence. We therefore cross-match the second and third reference samples with our entire catalog, without restricting the comparisons to the recommended sample. For the GALAH comparison, we additionally require $\texttt{xp\_snr\_mean}>20$. These selections yield 489 and 598,109 stars in common with the \emph{Kepler} and GALAH samples, respectively.

Figure~\ref{fig:F7} demonstrates the overall reliability of the stellar parameters derived from isochrone fitting through comparisons with independent measurements. Although our catalog reports initial stellar masses, mass loss is negligible relative to the typical mass uncertainties for the main-sequence and subgiant stars considered here. Our mass estimates agree well with those of \citet{Xiang25}, with a median relative difference of $2.4_{-4.7}^{+5.7}\%$. The comparison with the asteroseismic masses of \citet{Sayeed25} also shows good overall agreement, with a median relative difference of $-4.3_{-13.1}^{+12.7}\%$, although a mild mass-dependent systematic trend is evident. The stellar radii are well reproduced, with a median relative difference of $-4.3_{-5.4}^{+4.5}\%$ relative to the asteroseismic estimates.
An additional benefit of isochrone fitting is the improved determination of stellar surface gravities. Compared with the spectroscopic estimates from GALAH DR4, our $\log g$ and $T_{\rm eff}$ estimates exhibit median offsets of 0.040~dex and 72.4~K, with scatters of 0.068~dex and 134.2~K, respectively. For the atmospheric parameters directly inferred from XP spectra, Paper~I reports corresponding scatters of 0.14~dex and 116.1~K. Despite potential differences in sample selection, these results suggest that incorporating stellar evolutionary constraints improves the precision of surface gravity estimates by approximately a factor of two, while maintaining broadly comparable precision in effective temperature.

The more pronounced improvement in $\log g$ can be understood from the different observational constraints on these two parameters. Effective temperature is generally well constrained by stellar photometry owing to its tight correlation with intrinsic stellar colors \citep[e.g.,][]{Huang15, Casagrande21}. Moreover, the derivation of the intrinsic color used in our isochrone fitting already incorporates information on $T_{\rm eff}$ from the SpecCLIP catalog. Consequently, inferring $T_{\rm eff}$ through isochrone fitting introduces relatively little independent information beyond that already available from the SpecCLIP catalog. In contrast, the incorporation of distance information through absolute magnitudes places additional constraints on stellar luminosities and hence radii, which, together with the stellar masses inferred from isochrone fitting, allow for a more precise determination of surface gravity. Indeed, a similar approach, combining parallax-based luminosity estimates with stellar masses and effective temperatures, has been widely employed to determine surface gravities in previous studies \citep[e.g.,][]{Buder21,Sousa21}.

\subsection{Systematics across different isochrone models}

The choice of isochrone model can introduce systematic variations in the determination of stellar ages, masses, radii, surface gravities, and effective temperatures. To quantify these effects, we repeat the isochrone-fitting procedure for a randomly selected subset of our recommended sample using the PAdova and TRieste Stellar Evolution Code (\texttt{PARSEC}) version 1.2S \citep{Bressan12} and compare the resulting stellar parameter estimates with those obtained using our fiducial \texttt{MIST} version 2.5 models.

The comparisons between the stellar parameters derived using the two sets of isochrones are shown in Figure~\ref{fig:F8}. Overall, the two models yield consistent results for all five stellar parameters. The age differences between the \texttt{PARSEC} and \texttt{MIST} models are relatively small, with a median offset of $0.21\,\mathrm{Gyr}$ and a scatter of approximately $0.30\,\mathrm{Gyr}$. The corresponding median differences in stellar mass and radius are $-0.019\,M_{\odot}$ and $0.005\,R_{\odot}$, respectively, with scatters of approximately $0.020\,M_{\odot}$ and $0.031\,R_{\odot}$. For $\log g$ and $T_{\rm eff}$, the median differences are $-0.012\,\mathrm{dex}$ and $-6.6\,\mathrm{K}$, with scatters of approximately $0.015\,\mathrm{dex}$ and $29\,\mathrm{K}$, respectively.

These results suggest that the choice between the two sets of isochrones introduces small systematic offsets and modest scatter in the inferred stellar ages, masses, and radii. Nevertheless, these differences are unlikely to significantly affect the conclusions of most subsequent studies based on our catalog. The impact of the choice of isochrone model on the inferred surface gravities and effective temperatures is nearly negligible.

\section{Age--Metallicity Distribution}

The stellar age--metallicity distribution (AMD) encodes information about the chemical enrichment and assembly history of the Milky Way and has been examined in many studies using stellar age samples \citep{Xiang22, Sahlholdt22, Queiroz23, Gallart24, Cerqui25}. Broad agreement has been reached on the locations of different Galactic components in this plane, while the detailed substructure and its interpretation remain far from settled.

The thin disk AMD exhibits a complex morphology. Its constituent stars dominate at ages younger than approximately 8--9~Gyr \citep{Xiang22, Cerqui25} and span a broad region rather than following a single, tight, monotonic age--metallicity relation, with finer substructure reported in some studies. Several studies have reported a two-branch structure, with age increasing with metallicity along the metal-rich branch and decreasing with metallicity along the metal-poor branch \citep{Xiang22, Cerqui25}. The metal-rich branch is often attributed to stars that formed in the inner disk and subsequently migrated outwards to the solar neighborhood. A negative radial metallicity gradient, together with the greater time available for older stars to migrate, can produce an increase in age toward higher metallicity. The metal-poor branch may reflect the enrichment history of local star-forming gas, contributions from stars that migrated inwards from the outer disk, or a combination of both. As demonstrated by \citet{Xiang22}, the two-branch morphology becomes particularly apparent when the stellar density is normalized at each metallicity. Localized overdensities and age gaps have also been reported in the thin disk AMD by some studies \citep{Sahlholdt22, Gallart24}. These features may offer further insights into the chemodynamical evolution of the thin disk. By contrast, thick disk stars are predominantly around 10~Gyr old or older and generally trace a more coherent, inclined ridge in the AMD, extending from relatively younger, metal-rich stars to older, metal-poor stars \citep{Xiang22, Sahlholdt22, Cerqui25}, consistent with a relatively simple chemical enrichment history.

Figure~\ref{fig:F9} presents the AMD of our recommended sample, with the upper panel showing the unnormalized distribution and the lower panel showing the distribution after row normalization, in which the stellar density is normalized at each metallicity following \citet{Xiang22}. In the upper panel, the dominant population spans ages of approximately $1$--$8$~Gyr and metallicities between $-0.5$ and $0.3$~dex, corresponding to the thin disk. Its overall locus and metallicity dispersion are consistent with those reported in previous studies \citep[e.g.,][]{Xiang22, Queiroz23, Gallart24, Nataf24}. At older ages, the distribution exhibits a slanted envelope extending from roughly $(9~\mathrm{Gyr}\ \ 0.2~\mathrm{dex})$ to $(13~\mathrm{Gyr}\ \ -0.8~\mathrm{dex})$, reflecting the contribution of the thick disk population. The overall morphology of this envelope is likewise consistent with that reported by \citet{Xiang22}.

From the row-normalized AMD in the lower panel, which reveals finer structure more clearly, we find that our thin disk AMD also exhibits a distinct two-branch structure at ages younger than approximately $8$--$9$~Gyr and metallicities between approximately $-1.0$ and $0.5$~dex, similar to the patterns reported in previous studies \citep{Xiang22, Feuillet18}. At older ages, a distinct single sequence is also clearly visible, reflecting the contribution of the thick disk population. Furthermore, the metal-poor branch of the thin disk appears broader than the metal-rich branch. This broader morphology may reflect contributions from both stars born in the solar neighborhood and stars that migrated inwards from the outer disk. We also identify a localized overdensity along the metal-poor branch at ages of approximately $5$--$6$~Gyr and metallicities between approximately $-0.7$ and $-0.5$~dex. Its age is broadly consistent with the star formation enhancement at approximately $5.7$~Gyr reported by \citet{Ruiz-Lara20}, which they linked to the proposed first pericentric passage of the Sagittarius dwarf spheroidal galaxy (Sgr dSph). Interestingly, using a sample of outer-disk stars ($R>13.5~\mathrm{kpc}$), \citet{Das24} identified a similar overdensity at approximately $7$~Gyr. In comparison, both the overdensity identified in our recommended sample and the star formation enhancement reported by \citet{Ruiz-Lara20} in the solar neighborhood occur at somewhat younger ages than the outer-disk overdensity. If these features share a common origin and the apparent age offset is physical, they could reflect an episode of enhanced star formation initially triggered in the outer disk by Sgr dSph and subsequently propagating inward toward the solar neighborhood. Such a scenario is broadly consistent with the predictions of hydrodynamical simulations \citep{Annem24}. However, the overdensity itself could arise from selection effects or systematic uncertainties in the inferred stellar parameters, and its origin requires further investigation. We also note a small, apparently anomalous excess of young, metal-poor stars. A cross-match with a subsample of stars with LAMOST spectroscopic metallicities suggests that this excess is primarily associated with a very small fraction of stars whose metallicities are inaccurately estimated.

\section{Summary}

In this work, we present stellar age estimates for more than 360 million stars with a mean XP spectral signal-to-noise ratio greater than 10, using a Bayesian isochrone-fitting framework applied to the \emph{Gaia} DR4 SpecCLIP catalog. Within the same framework, we also derive initial stellar masses and radii and provide isochrone-based estimates of effective temperatures and surface gravities. Given the strong dependence of the reliability of stellar age estimates on stellar evolutionary stage and the quality of the input stellar parameters, we further define a recommended sample consisting of MSTO and subgiant stars that satisfy additional quality criteria. The recommended sample contains 10,266,976 stars, with a median relative age uncertainty of approximately $17\%$. The stellar parameters derived through isochrone fitting in this work will be incorporated into the full SpecCLIP catalog (Paper I), and the data model of our catalog is presented in Appendix~\ref{app:catalog}.

To assess the reliability of our age estimates, we perform a series of validation tests using the recommended sample. Comparisons with the spectroscopic ages from \citet{Xiang25} and the literature ages of OCs show good agreement, while the independently derived ages of wide-binary components exhibit strong internal consistency. These validation tests demonstrate that reliable stellar ages can be obtained for MSTO and subgiant stars using the stellar parameters provided by the \emph{Gaia} DR4 XP SpecCLIP catalog after applying appropriate quality selections.

Comparisons with independent measurements from previous studies confirm the overall reliability of our stellar masses, radii, effective temperatures, and surface gravities. In particular, incorporating stellar evolutionary constraints through isochrone fitting improves the precision of $\log g$ estimates by approximately a factor of two relative to those derived directly from XP spectra in the SpecCLIP catalog.

As an initial scientific application of our age catalog, we examine the AMD of our recommended sample. Its broad morphology is consistent with that reported in previous studies, highlighting the potential of the catalog for investigating the chemo-dynamical evolution of the Milky Way. The row-normalized AMD reveals the characteristic two-branch structure of the thin disk and a distinct single sequence associated with the old thick-disk population, as also found in previous studies \citep[e.g.,][]{Xiang22}. The two-branch morphology of the thin disk may be partly attributed to stellar radial migration. We also identify a localized overdensity along the metal-poor branch at ages of approximately $5$--$6$~Gyr and metallicities between $-0.7$ and $-0.5$~dex. This feature may be associated with an episode of enhanced star formation triggered by a disk passage of the Sgr dSph, although its robustness and physical origin require further investigation.

We emphasize that, although our age validation tests and AMD analysis focus on the recommended sample, stars outside this selection may still be suitable for a variety of scientific applications.  Depending on their specific scientific goals, users may therefore adopt their own selection criteria and include additional stars beyond the recommended sample. However, since evolutionary stages beyond the RGB are excluded from our isochrone fitting, the age estimates for horizontal-branch stars, red clump stars, and stars at more advanced evolutionary stages should not be used.

Finally, thanks to the unprecedented coverage of \emph{Gaia} DR4 XP spectra, our catalog provides stellar age estimates for more than 360 million stars. Even when restricted to the recommended sample of approximately 10 million MSTO and subgiant stars, it remains one of the largest catalogs of stars with age estimates to date. This unprecedented sample size enables detailed investigations of the chemo-dynamical evolution of the Milky Way, allowing Galactic structures and evolutionary signatures to be explored with significantly improved statistical power. The accompanying estimates of initial stellar masses and radii further extend the scientific utility of the catalog to studies of stellar populations and stellar evolution.
\newpage
\noindent {\bf Acknowledgments}
This work acknowledges the support from National Key R\&D Programme of China (Grant Nos. 2025YFF0510603 and 2024YFA1611903), the National Natural Science Foundation of China (NSFC Grant No. 12422303), the Young Scholar Program of Beijing Academy of Science and Technology (24CE-YS-08) and Beijing Natural Science Foundation (No. 1242016). X.Z. has been supported by a grant from Schmidt Sciences. PD acknowledges the support of a UKRI Future Leaders Fellowship UKRI2762.

This work has made use of the data from LAMOST (Large Sky Area Multi-Object Fiber Spectroscopic Telescope, also known as the Guoshoujing Telescope) (https://cstr.cn/31118.02.LAMOST). LAMOST is a Chinese national mega-science facility, operated by National Astronomical Observatories, Chinese Academy of Sciences.

This work has made use of data from the European Space Agency (ESA) mission \textit{Gaia} (\url{https://www.cosmos.esa.int/gaia}), processed by the \textit{Gaia} Data Processing and Analysis Consortium (DPAC; \url{https://www.cosmos.esa.int/web/gaia/dpac/consortium}). Funding for DPAC has been provided by national institutions, in particular those participating in the \textit{Gaia} Multilateral Agreement.

We acknowledge the use of OpenAI's ChatGPT models for code development, data-analysis assistance, and manuscript editing. All AI-assisted content was reviewed, verified, and further edited by the authors, who take full responsibility for the accuracy and integrity of this work.

\appendix

\section{Catalog Data Model}
\label{app:catalog}

The parameters derived in this work will be incorporated into the full SpecCLIP catalog (Paper I). Table~\ref{tab:catalog} summarizes the data model of the 17 columns contributed by this work (columns 50--66 of the full catalog). These columns provide five stellar parameters inferred through Bayesian isochrone fitting: stellar age, initial mass, radius, effective temperature, and surface gravity, together with their corresponding posterior percentiles and two flags for sample selection and quality assessment.

For each stellar parameter $X$, we provide the 16th, 50th, and 84th percentiles of its posterior distribution, denoted by $X_{16}$, $X_{50}$, and $X_{84}$, respectively. We adopt the posterior median $X_{50}$ as the best estimate of each parameter. The corresponding lower and upper uncertainties can be calculated as $X_{50}-X_{16}$ and $X_{84}-X_{50}$, respectively.

Two additional flags are provided to facilitate sample selection. The flag \texttt{age\_recom} indicates whether a star belongs to the recommended sample defined in Section~\ref{sec:data_selection}, while \texttt{age\_valid} indicates whether a finite and positive age estimate is available. For studies requiring reliable stellar ages, we recommend selecting stars with both \texttt{age\_recom}$=1$ and \texttt{age\_valid}$=1$. The \emph{Gaia} DR4 source identifier can be used to cross-match this catalog with the other catalogs in the SpecCLIP series to obtain additional stellar parameters and observational information.

\begin{deluxetable*}{clcl}
\tabletypesize{\small}
\tablewidth{0pt}
\tablecaption{Data Model of the Isochrone-fitting Results in the SpecCLIP Catalog
\label{tab:catalog}}
\tablehead{
\colhead{Column} &
\colhead{Name} &
\colhead{Unit} &
\colhead{Description}
}
\startdata
50 & \texttt{iso\_age\_p16}     & Gyr         & 16th percentile of stellar age \\
51 & \texttt{iso\_age\_p50}     & Gyr         & Median stellar age \\
52 & \texttt{iso\_age\_p84}     & Gyr         & 84th percentile of stellar age \\
\hline
53 & \texttt{iso\_mini\_p16}    & $M_{\odot}$ & 16th percentile of initial stellar mass \\
54 & \texttt{iso\_mini\_p50}    & $M_{\odot}$ & Median initial stellar mass \\
55 & \texttt{iso\_mini\_p84}    & $M_{\odot}$ & 84th percentile of initial stellar mass \\
\hline
56 & \texttt{iso\_radius\_p16}  & $R_{\odot}$ & 16th percentile of stellar radius \\
57 & \texttt{iso\_radius\_p50}  & $R_{\odot}$ & Median stellar radius \\
58 & \texttt{iso\_radius\_p84}  & $R_{\odot}$ & 84th percentile of stellar radius \\
\hline
59 & \texttt{iso\_teff\_p16}    & K           & 16th percentile of effective temperature \\
60 & \texttt{iso\_teff\_p50}    & K           & Median effective temperature \\
61 & \texttt{iso\_teff\_p84}    & K           & 84th percentile of effective temperature \\
\hline
62 & \texttt{iso\_logg\_p16}    & ---         & 16th percentile of $\log g$ \\
63 & \texttt{iso\_logg\_p50}    & ---         & Median $\log g$ \\
64 & \texttt{iso\_logg\_p84}    & ---         & 84th percentile of $\log g$ \\
\hline
65 & \texttt{age\_recom}       & ---         & Recommended sample flag (1 = yes, 0 = no) \\
66 & \texttt{age\_valid}       & ---         & Valid age estimate flag (1 = yes, 0 = no) \\
\enddata
\end{deluxetable*}

\newpage
\bibliographystyle{aasjournal}
\bibliography{lamost.bib}
\end{document}